\documentclass[11pt,a4paper]{article}
\usepackage[T1]{fontenc}
\usepackage{graphicx}
\usepackage{amsmath}
\usepackage[margin=2.5cm]{geometry}
\usepackage[authoryear,round]{natbib}
\usepackage{booktabs}
\usepackage[colorlinks=true,allcolors=blue]{hyperref}
\usepackage{parskip}

\newcommand{\degr}{\ensuremath{^\circ}}
\newcommand{\arcsec}{\ensuremath{^{\prime\prime}}}

\title{Precessing thermal jets dilute scattered light in SS~433:\\IXPE upper limits on core polarisation}
\author{Navya Raj$^{1}$, Sayantan Bhattacharya$^{2}$, and Sudip Bhattacharyya$^{2}$\\[4pt]
{\small $^{1}$Department of Physics, National Institute of Technology Raipur, G.E. Road, Raipur 492010, Chhattisgarh, India}\\
{\small $^{2}$Department of Astronomy and Astrophysics, Tata Institute of Fundamental Research, Mumbai 400005, India}\\[4pt]
{\small E-mail: sayantan.bhattacharya@tifr.res.in}}
\date{}

\begin{document}
\maketitle
\begin{abstract}
SS~433 is a microquasar with precessing jets, and the Imaging X-ray Polarimetry Explorer (IXPE) has detected strongly polarised synchrotron X-rays from its eastern lobe. The X-rays from the core, where the jets are launched, could instead be unpolarised thermal emission from the jets, or polarised light from a hidden central engine scattered by a funnel in the wind. We report the first search for X-ray polarisation from the core, using 387~ks of IXPE data with NuSTAR and Swift spectra. A pointing error shifts the IXPE image by $17\arcsec$ and gives an artificial polarisation of 19~per~cent in a small region at the catalogue position, which centred regions avoid. The core is not polarised: the polarisation degree is $0.9\pm1.7$~per~cent in 2--8~keV (99~per~cent upper limit 3.9~per~cent). The spectrum supports a thermal origin: the emission lines are Fe\,{\sc xxv} and Ni\,{\sc xxvii} Doppler shifted by both jets, and their shifts give a precession phase within 0.04~cycles of the standard ephemeris. Unpolarised jets dilute any scattered light: for a funnel of half-angle $10\degr$--$30\degr$, single scattering gives a polarisation of 55--95~per~cent, so scattered light can supply only 4--7~per~cent of the 2--8~keV flux, less than the 14--31~per~cent in the hard excess. The excess must be depolarised, arise in a wide funnel, or not be scattered light. The core is dominated by thermal emission from the precessing jets, unlike Cygnus~X-3, and the limits test funnel models of super-critical accretion.
\end{abstract}


\section{Introduction}
\label{sec:intro}

SS~433 is a Galactic microquasar in which a compact object accretes at a super-critical rate from a massive companion star at a distance of about 5.5~kpc \citep{Blundell2004}, with an orbital period of 13.08~d. It launches two opposite jets with a speed of $0.26c$ that precess with a period of about 162~d \citep{Margon1984,Fabrika2004} and inflate the W50 nebula.

The jets end in two extended lobes about 30~pc from the binary. The heads of the lobes emit hard X-ray synchrotron emission and very-high-energy gamma rays, which makes SS~433 a site of particle acceleration \citep{Abeysekara2018}. IXPE measured a high X-ray polarisation degree of 38--77~per~cent in the eastern lobe, with a polarisation angle that indicates a magnetic field along the jet \citep{Kaaret2024,Fan2026}, whereas the western lobe is consistent with no polarisation and less polarised than the eastern one \citep{Kaaret2026}. The X-ray polarisation of SS~433 has so far been measured only in these lobes, where the jets are far from the binary and the emission is nonthermal.

The X-rays from the core, within an arcminute of the binary, have a different character. The spectrum can be fitted by hot gas at 10--30~keV, together with iron and other emission lines that the jets Doppler shift \citep{Kotani1996,Marshall2002,Brinkmann2005}, and a cooling baryonic jet \citep{Khabibullin2016jet}. An excess above this spectrum at energies above 15~keV has been attributed by \citet{Middleton2021} to light from a luminous central source that is scattered towards us by the walls of a funnel in the thick wind, which would make SS~433 an ultraluminous X-ray source if seen along the jets; a hotter component of the jets is the alternative they discuss. Cygnus~X-3 may be a similar accretor, and its X-rays are strongly polarised, as expected for scattered light \citep{Veledina2024}. The polarisation of the core is therefore a direct test of these pictures, because thermal emission and spectral lines from hot gas are unpolarised, whereas light scattered from an asymmetric funnel is polarised. \citet{Ahlberg2026} expect scattering from the funnel to be polarised above 50~per~cent at the inclination of SS~433, but also expect the direct emission of the jets to dilute it strongly, and note that this cannot yet be predicted quantitatively.

We observed the core with IXPE \citep{Weisskopf2022} together with NuSTAR and Swift. To our knowledge, no measurement of, or limit on, the X-ray polarisation of the core has been reported, so this is the first search. We describe the data in Section~\ref{sec:obs}, measure the polarisation in Section~\ref{sec:pol}, analyse the spectra and jet kinematics in Section~\ref{sec:spec}, and interpret the non-detection, in the context of the polarised lobes, in Section~\ref{sec:disc}.

\section{Observations}
\label{sec:obs}

\begin{figure}
\centering
\includegraphics[width=\textwidth]{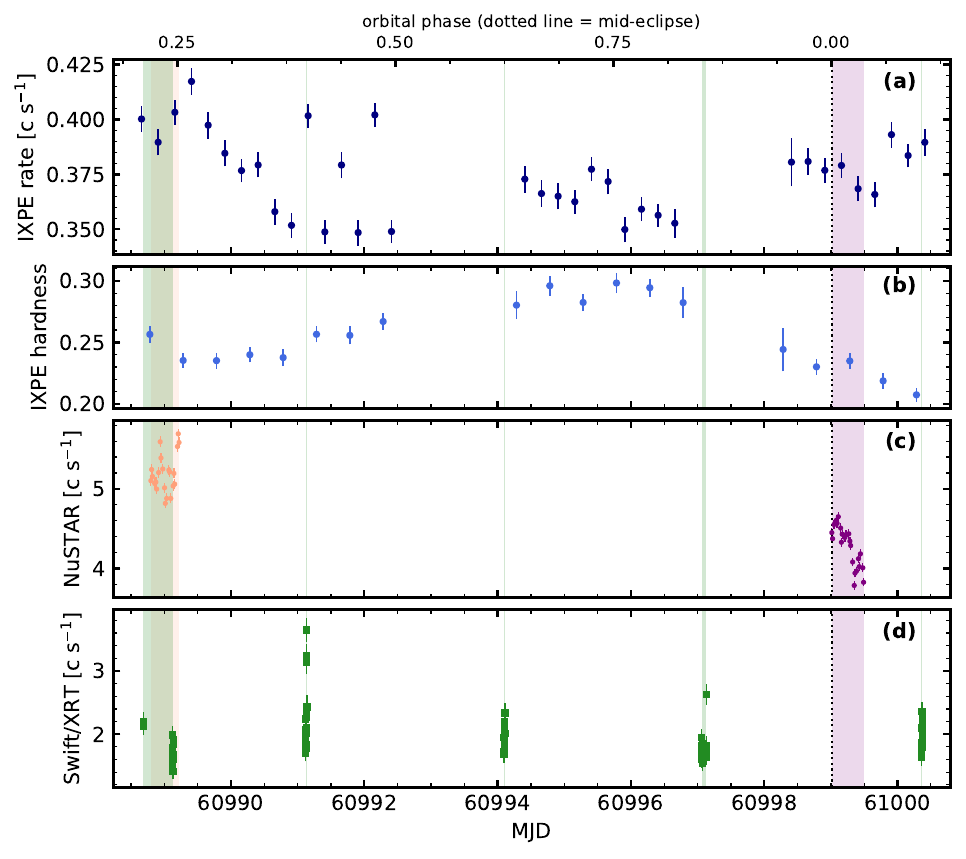}
\caption{Light curves during the IXPE observation: (a) IXPE 2--8~keV count rate, (b) IXPE hardness ratio (4--8~keV over 2--4~keV), (c) NuSTAR 3--25~keV rate per module, and (d) Swift/XRT rate. The top axis is orbital phase, the dotted line marks the mid-eclipse, and shaded bands mark the NuSTAR and Swift exposures. The source varies by about 20~per~cent and softens towards the eclipse, so we test that our polarisation limits hold in sub-intervals (Section~\ref{sec:results}).}
\label{fig:lc}
\end{figure}

IXPE observed SS~433 from 2025 November 9 to 21 for 387~ks with each of its three detectors (ObsID 04002899), covering nearly one orbit, from orbital phase 0.2 through the eclipse of the compact object (phase 0, MJD 60999.0) to phase 0.1, at a precession phase of 0.66--0.74 \citep{Cherepashchuk2019}. We analysed the data with \textsc{ixpeobssim} \citep{Baldini2022} using the weighted analysis of \citet{DiMarco2022}, and measured polarisation angles from north through east. Broadband spectra come from NuSTAR \citep{Harrison2013} and Swift/XRT \citep{Gehrels2004,Burrows2005} observations (Table~\ref{tab:obs}). The first NuSTAR and Swift observations, at the start of the IXPE exposure, are used in the main spectral analysis, and the later ones show how the spectrum evolved (Appendix~\ref{app:epochs}). The brightness and spectrum vary during the observation (Fig.~\ref{fig:lc}), so we check that our results hold in different parts of it.

\begin{figure}
\centering
\includegraphics[width=\textwidth]{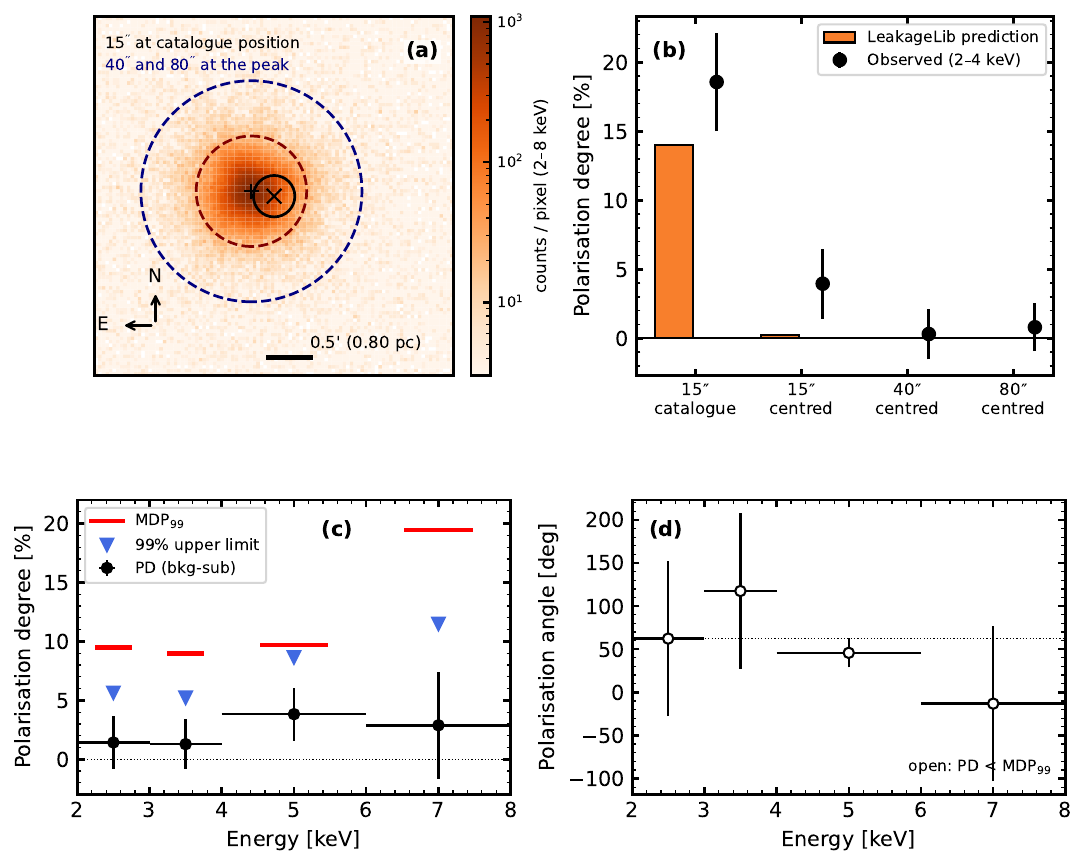}
\caption{Polarisation measurement. (a) 2--8~keV IXPE image with a $15\arcsec$ circle at the catalogue position (solid; cross) and $40\arcsec$ and $80\arcsec$ circles centred on the emission peak (dashed; plus sign); a pointing error puts the peak $17\arcsec$ west of the catalogue position. (b) Polarisation in 2--4~keV in each region (points) and the instrumental halo expected from LeakageLib (bars): a small region at the catalogue position gives an artificial 19~per~cent signal that centred regions avoid (Section~\ref{sec:aperture}). (c) Polarisation degree in four bands in the $80\arcsec$ circle with $1\sigma$ errors, minimum detectable polarisation (red bars), and 99~per~cent upper limits (triangles). (d) Polarisation angle, wrapped around the lowest band, with open symbols where the polarisation is below the minimum detectable value. No band is significant (Section~\ref{sec:results}, Table~\ref{tab:pol}).}
\label{fig:meas}
\end{figure}

\begin{table}
\centering
\caption{Observations of SS~433 used in this work (Section~\ref{sec:obs}).}
\label{tab:obs}
\begin{tabular}{llcccc}
\hline
Observatory & ObsID & Start (UT) & Exposure$^{a}$ (ks) & Phase$^{b}$ & Use$^{c}$\\
\hline
IXPE & 04002899 & 2025 Nov 9 12:48 & 387 & 0.20--0.11 & P, S\\
NuSTAR & 31102002002 & 2025 Nov 9 19:02 & 20.6 & 0.22 & S\\
NuSTAR & 31102002004 & 2025 Nov 20 00:11 & 23.2 & 0.00 & V\\
Swift/XRT & 03400206001 & 2025 Nov 9 16:25 & 1.8 & 0.21 & S\\
Swift/XRT & 00035190044 & 2025 Nov 12 02:52 & 1.7 & 0.40 & L\\
Swift/XRT & 00035190046 & 2025 Nov 18 01:24 & 1.5 & 0.85 & V\\
Swift/XRT & 00035190047 & 2025 Nov 21 08:28 & 1.6 & 0.10 & V\\
\hline
\end{tabular}

\medskip
\begin{minipage}{0.9\textwidth}
\footnotesize
$^{a}$Live time per detector for IXPE; good time for NuSTAR (per module) and Swift. $^{b}$Orbital phase at the start, with phase 0 at eclipse (MJD 60999.0); uncertainty about 0.03. $^{c}$P: polarisation (Section~\ref{sec:pol}); S: joint spectral and polarisation fit (Section~\ref{sec:spec}); V: spectral variability (Appendix~\ref{app:epochs}); L: light curve only.
\end{minipage}
\end{table}

\section{Polarisation of the core}
\label{sec:pol}

\subsection{Choice of the extraction region and leakage}
\label{sec:aperture}

IXPE's mirrors scatter part of the light into a halo around the source whose polarisation is instrumental: it points radially outward and reaches tens of per cent at $10\arcsec$--$40\arcsec$ from the peak \citep{Bucciantini2023,Dinsmore2024}. It cancels in a circle centred on the peak, but not in a small or off-centre region.

In this observation the IXPE sky frame is centred on the catalogue position ($\alpha=287.9565\degr$, $\delta=+4.98272\degr$), but the X-ray peak lies $16.6\arcsec$ west and $3.8\arcsec$ north of it in all three detectors, with the same offset to $0.5\arcsec$ in the three sub-observations. The Swift/XRT position agrees with the catalogue to $3\arcsec$, so it is the IXPE image that is shifted. Four IXPE observations of LMC~X-3 show shifts of $6\arcsec$--$39\arcsec$ that differ between pointings but are common to the detectors, which indicates an error in the reconstructed pointing of the spacecraft. Errors of this kind have been reported for IXPE, and the image is then registered on the source \citep{Vink2022}. A $15\arcsec$ circle at the catalogue position covers part of the source and part of the halo and gives $18.6\pm3.6$~per~cent at $-77\degr$ in 2--4~keV, close to the 14~per~cent at $-80\degr$ predicted by a model of the halo \citep[LeakageLib;][]{Dinsmore2024}. Any small region at the catalogue position of a bright source gives such an artificial signal when the pointing is offset by a comparable amount. We therefore use circles centred on the measured peak with radii of at least $40\arcsec$ (Fig.~\ref{fig:meas}a,b).

\subsection{Measurement and upper limits}
\label{sec:results}

In a circle of radius $80\arcsec$ around the peak (145,000 counts in 2--8~keV), the polarisation degree is $0.9\pm1.7$~per~cent with no constrained angle, and no energy band is significant (Table~\ref{tab:pol}, Fig.~\ref{fig:meas}c,d). Because the polarisation degree cannot be negative, a value near zero is informative only together with the largest polarisation the data allow, the 99~per~cent upper limit, which is 3.9~per~cent in 2--8~keV (Appendix~\ref{app:ul}). The minimum detectable polarisation (MDP) describes the sensitivity, not the result: the MDP is 7.2~per~cent in 2--8~keV, and a source more polarised than this would have been detected with 99~per~cent confidence.

\begin{table}
\centering
\caption{Polarisation of the core in a centred circle of radius $80\arcsec$ (Section~\ref{sec:results}).}
\label{tab:pol}
\begin{tabular}{lrrrrrr}
\hline
Band & $N^{a}$ & PD$^{b}$ & $\sigma^{c}$ & $\psi^{d}$ & MDP$_{99}^{e}$ & UL$_{99}^{f}$\\
(keV) & & (\%) & (\%) & ($\degr$) & (\%) & (\%)\\
\hline
2--3 & 79475 & 1.4 & 2.2 & -- & 9.5 & 5.6\\
3--4 & 36627 & 1.3 & 2.1 & -- & 9.0 & 5.2\\
4--6 & 22927 & 3.8 & 2.3 & $46\pm17$ & 9.7 & 8.6\\
6--8 & 6453 & 2.9 & 4.5 & -- & 19.5 & 11.5\\
2--8 & 145482 & 0.9 & 1.7 & -- & 7.2 & 3.9\\
\hline
\end{tabular}

\medskip
\begin{minipage}{\columnwidth}
\footnotesize
The three detectors are summed and the background is subtracted. $^{a}$Counts in the source region. $^{b}$Measured polarisation degree, not corrected for the positive bias. $^{c}$$1\sigma$ uncertainty on the normalised Stokes parameters. $^{d}$Polarisation angle, north through east, given only where PD exceeds $1\sigma$. $^{e}$Minimum detectable polarisation at 99~per~cent confidence, $4.29\,\sigma$. $^{f}$99~per~cent upper limit on the true polarisation degree (Appendix~\ref{app:ul}).
\end{minipage}
\end{table}

The result is robust. The 2--8~keV limits are 4.3, 4.3, 3.9, and 4.7~per~cent for radii of $40\arcsec$, $60\arcsec$, $80\arcsec$, and $100\arcsec$; 6.0 and 5.9~per~cent in the two halves of the observation, higher only because each half has half the counts; and 4.8~per~cent before the eclipse and 8.9~per~cent in the last 2.5~d, which cover the eclipse. The largest value in any band, $3.8\pm2.3$~per~cent at $46\degr\pm17\degr$ in 4--6~keV, is only $1.7\sigma$. An independent analysis by one of us (N.R.) with unweighted Stokes parameters in a $60\arcsec$ circle found $0.8\pm1.6$, $6.4\pm2.4$, and $1.2\pm4.0$~per~cent in 2--4, 4--6, and 6--8~keV, and we reproduce it ($0.6\pm1.3$, $5.8\pm2.1$, and $1.8\pm4.3$~per~cent). The 4--6~keV band then reaches $2$--$3\sigma$ at $51\degr\pm14\degr$ to $52\degr\pm10\degr$. This value stays below the minimum detectable polarisation, appears in one of three or four bands, and depends on the aperture and the estimator, so we do not regard it as a detection, but it is the only hint of polarisation in the data.

\section{Spectra, jet kinematics, and polarisation of the components}
\label{sec:spec}

\subsection{Thermal jets and their lines}
\label{sec:model}

We fit the IXPE, NuSTAR, and Swift spectra together in \textsc{xspec} \citep{Arnaud1996} with the $\chi^2$ statistic, the abundances of \citet{Wilms2000}, the cross-sections of \citet{Verner1996}, and free relative normalisations between the instruments. The model is thermal bremsstrahlung absorbed by a column of $1.6\times10^{22}$~cm$^{-2}$, with two narrow emission lines at 6.5 and 7.6~keV and a broad component at 5.7~keV (Table~\ref{tab:spec}, Fig.~\ref{fig:spec}a). The broad component is phenomenological: it absorbs the excess of the continuum and unresolved lines, and its width reaches the upper limit we allow. Widening the limit improves the fit ($\chi^2=1222$ for 1022 degrees of freedom) without changing the limit on the polarisation of the whole emission (4.6~per~cent at 99~per~cent; Section~\ref{sec:components}). The narrow lines are Fe\,{\sc xxv} (6.70~keV) and Ni\,{\sc xxvii} (7.81~keV) Doppler shifted by the jets, as the next section shows.

\begin{table}
\centering
\caption{Best-fit parameters of the joint spectral model (Section~\ref{sec:model}).}
\label{tab:spec}
\begin{tabular}{llc}
\hline
Component & Parameter & Value$^{a}$\\
\hline
tbabs & $N_{\rm H}$ ($10^{22}$~cm$^{-2}$) & $1.63\pm0.09$\\
bremss & $kT$ (keV) & $22.4^{+0.7}_{-0.6}$\\
 & norm$^{b}$ ($10^{-2}$) & $2.80\pm0.03$\\
Gaussian (Fe\,{\sc xxv}) & $E$ (keV) & $6.472^{+0.008}_{-0.009}$\\
 & $\sigma$ (keV) & $0.185^{+0.014}_{-0.016}$\\
 & norm$^{c}$ ($10^{-4}$) & $12.0^{+0.7}_{-1.0}$\\
Gaussian (broad) & $E$ (keV) & $5.65^{+0.28}_{-0.23}$\\
 & $\sigma$ (keV) & $>0.61^{d}$\\
 & norm$^{c}$ ($10^{-4}$) & $4.1^{+0.8}_{-0.7}$\\
Gaussian (Ni\,{\sc xxvii}) & $E$ (keV) & $7.558^{+0.015}_{-0.016}$\\
 & $\sigma$ (keV) & $0.206^{+0.024}_{-0.022}$\\
 & norm$^{c}$ ($10^{-4}$) & $4.76^{+0.28}_{-0.29}$\\
\hline
Constants$^{e}$ & IXPE DU1 & $0.780\pm0.010$\\
 & IXPE DU2 & $0.791\pm0.011$\\
 & IXPE DU3 & $0.777\pm0.010$\\
 & NuSTAR FPMB & $1.010\pm0.009$\\
 & Swift/XRT & $0.850\pm0.035$\\
\hline
$\chi^2$/dof & & 1259.1/1022\\
\hline
\end{tabular}

\medskip
\begin{minipage}{\columnwidth}
\footnotesize
$^{a}$Errors at 90~per~cent confidence for one parameter. $^{b}$\textsc{xspec} normalisation of the bremsstrahlung model. $^{c}$Photons cm$^{-2}$ s$^{-1}$. $^{d}$Pegged at the upper limit of 0.7~keV; the lower bound is given. $^{e}$Relative to NuSTAR FPMA (fixed to 1); they absorb differences in aperture, calibration, and long observing time of IXPE.
\end{minipage}
\end{table}

\subsection{Jet kinematics and the precession phase}
\label{sec:kinematics}

The approaching and receding jets have Doppler factors $1+z=\gamma(1\mp\beta\cos\eta)$ with $\cos\eta=\sin\theta\sin i\cos2\pi\psi+\cos\theta\cos i$, where $\psi$ is the precession phase. We take $\beta=0.2602$, $\theta=19.85\degr$, and $i=78.83\degr$ \citep{Margon1989}, and compute $\psi$ from the standard ephemeris, $T_3=\mathrm{JD}\,2443507.47+162.375\,E$ \citep{Cherepashchuk2019}, with $\psi=0$ at maximum separation of the moving lines. This is equivalent to the ephemeris of \citet{Eikenberry2001} and gives $\psi=0.665$ and $0.728$ at the middle of the two NuSTAR observations (epochs 1 and 2).

\begin{figure}
\centering
\includegraphics[width=\textwidth]{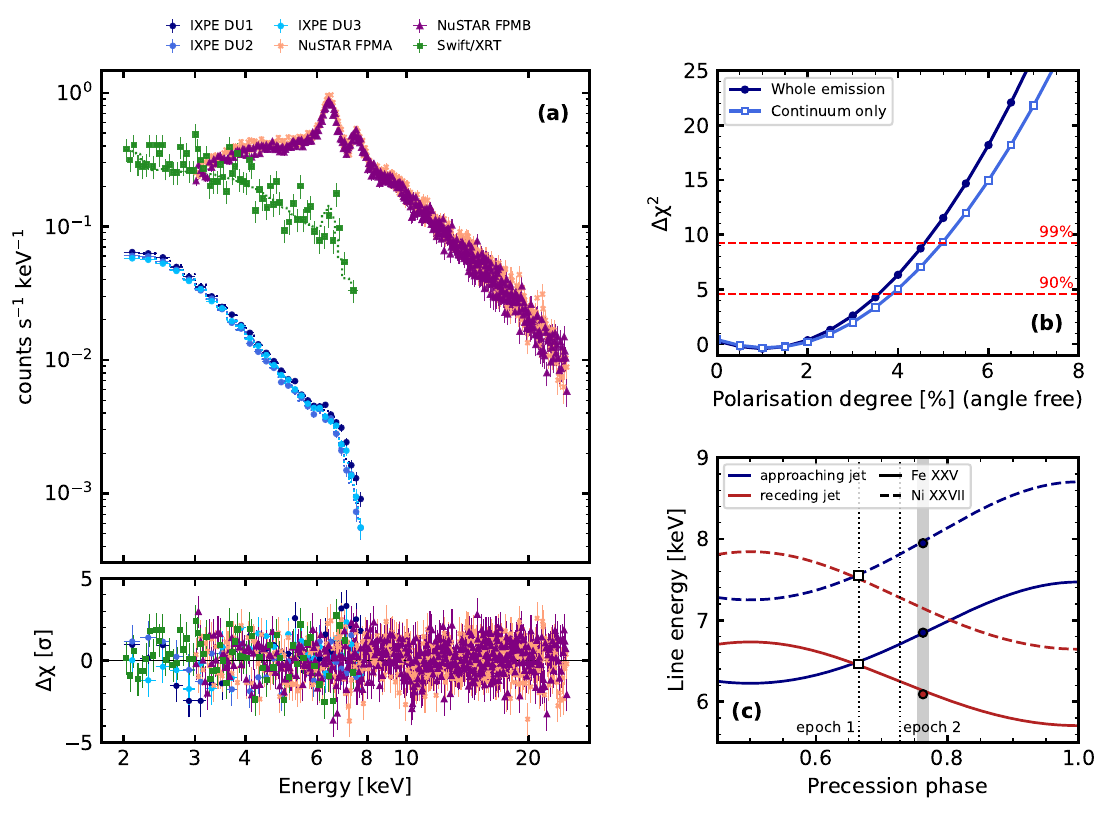}
\caption{Spectrum, polarisation limits, and jet kinematics. (a) IXPE, NuSTAR, and Swift/XRT spectra with the best-fit thermal model with lines (dotted) and residuals. (b) Change in $\chi^2$ with the assumed polarisation degree for the whole emission and the continuum alone; both are flat near zero and give 99~per~cent limits of 4.6 and 5.0~per~cent (Section~\ref{sec:components}). (c) Fe\,{\sc xxv} (solid) and Ni\,{\sc xxvii} (dashed) line centroid energies of the approaching (blue) and receding (red) jets from the kinematic model. In epoch 1 the lines (squares) sit where the jets cross; in epoch 2 the three separated lines (circles) are fitted by one phase, $0.763\pm0.007$ (grey band), later than the ephemeris (dotted lines) by 0.035 cycles. The jets precess in step with the standard ephemeris (Section~\ref{sec:kinematics}).}
\label{fig:spec}
\end{figure}

In epoch 1 the jets are seen sideways ($\cos\eta=0$ at $\psi=0.658$), so their lines overlap in one narrow pair at $1+z=\gamma$; the measured 6.46 and 7.55~keV give $1+z=1.037$ for Fe\,{\sc xxv} and Ni\,{\sc xxvii}, as expected (squares in Fig.~\ref{fig:spec}c). In epoch 2 the lines are separated. The approaching-jet lines of Fe\,{\sc xxv} and Ni\,{\sc xxvii} at 6.85 and 7.94~keV and the receding-jet line of Fe\,{\sc xxv} at 6.09~keV are all fitted by one phase, $\psi=0.763\pm0.003$ (statistical) $\pm0.006$ (energy scale of 20~eV), with $\chi^2=5$ for three lines (circles in Fig.~\ref{fig:spec}c). The ephemeris gives 0.728, so the phase is later by 0.035 cycles (5.7~d), less than the phase scatter of up to 0.1 cycles over about ten days seen in the optical jets \citep{Eikenberry2001}. The jets therefore precess in step with the standard ephemeris. The parameters of \citet{Eikenberry2001} change the phase by less than 0.01, but the period of $162.50\pm0.03$~d that \citet{Margon1989} derived from ten years of data would give 0.586 and 0.649 and is superseded.

The receding-jet lines test this further. For the epoch-2 approaching-jet energy the model predicts receding-jet lines of Fe\,{\sc xxv} and Ni\,{\sc xxvii} at 6.13 and 7.15~keV, and adding them improves $\chi^2$ by 149 for three extra parameters. A fit of the NuSTAR spectra alone, made independently by N.R. and reproduced by us, finds the same three lines in epoch 2 (Appendix~\ref{app:lines}). Part of the broad component is therefore made of receding-jet lines, and the line emission, and the continuum where the shifts of the two jets overlap, come from the jets.

\subsection{Polarisation of the components}
\label{sec:components}

With the spectral shape fixed to the best fit, the whole emission has a best-fit polarisation of 0.6~per~cent, and allowing polarisation does not improve the fit ($\Delta\chi^2=0.3$). The limits are 3.6~per~cent (90~per~cent confidence) and 4.6~per~cent (99~per~cent), as in the direct measurement of Section~\ref{sec:results}. The thermal continuum alone has a best-fit polarisation of 0.8~per~cent ($\Delta\chi^2=0.4$) and limits of 3.9 and 5.0~per~cent, and the emission lines, which have fewer counts, 4.6~per~cent ($\Delta\chi^2=0.2$) and limits of 29 and 39~per~cent (Fig.~\ref{fig:spec}b).

\subsection{A polarised hard component}
\label{sec:hard}

If the excess above the thermal spectrum is scattered light, it might be polarised. We added a second continuum, either a cutoff power law or a hotter thermal component, carrying 31 or 14~per~cent of the 2--8~keV flux (the data do not require it). When both components may be polarised, the fit allows about 4~per~cent for the jet and 8~per~cent for the hard component, with angles that differ by about $100\degr$, so their contributions cancel. The jet then has no upper limit, and the hard component alone is limited only to 44~per~cent (90~per~cent) and 58~per~cent (99~per~cent) for the power law. We therefore constrain the total emission, not the hard component separately. If instead the thermal jet is unpolarised (Section~\ref{sec:dilution}), the hard component is limited to 12~per~cent (99~per~cent) for the power law and 28~per~cent for the thermal component, equal to the limit on the total divided by its flux fraction.

We also used the Compton reflection models pexrav \citep{Magdziarz1995} and pexmon (which adds fluorescent lines), as \citet{Middleton2021} did, with reflection only, an inclination of $78\degr$, and a cutoff energy of 100 or 300~keV. They fit better than the power law ($\chi^2=1260$--1277 against 1390 for 1023 degrees of freedom) and give a reflected fraction of 25--28~per~cent of the 2--8~keV flux (18--25~per~cent in 2--4~keV and 29--37~per~cent in 4--6~keV). With an unpolarised jet, the polarisation of the reflected light is below 16--20~per~cent (99~per~cent). The fit prefers a steep spectrum, so in the IXPE band this component describes the excess and is not a measurement of reflection.

\section{Discussion}
\label{sec:disc}

The central result is that the core of SS~433 is not detectably polarised, in contrast with the strongly polarised eastern lobe. We first turn this non-detection into limits on scattered light (Sections~\ref{sec:dilution} and \ref{sec:funnel}), then discuss what they imply for the origin of the hard excess and for super-critical accretion (Section~\ref{sec:implications}), and finally place the core in the context of the lobes and of other sources (Section~\ref{sec:compare}).

\subsection{Thermal jets dilute scattered light}
\label{sec:dilution}

The non-detection is expected if the core X-rays are thermal emission from the jets, and it limits any scattered light. Emission from different regions is incoherent, so the Stokes parameters of the components add. For components with flux fractions $f_i$, polarisation degrees $P_i$, and angles $\psi_i$, the observed polarisation degree is
\begin{equation}
{\rm PD}=\left|\sum_i f_i\,P_i\,e^{2i\psi_i}\right|\le\sum_i f_i\,P_i ,
\end{equation}
with equality only if all angles are equal, so cancellation can only lower it. Hot gas with an isotropic distribution of electron velocities has no preferred direction, so its emission is unpolarised, and so are its lines unless they are scattered in an anisotropic radiation field. A Lorentz boost with the jet velocity does not turn unpolarised light into polarised light, and pressure anisotropy of the electrons could polarise thermal bremsstrahlung by only about 0.1~per~cent \citep{Komarov2016}. With unpolarised jets and one scattered component with flux fraction $f_{\rm s}$ and polarisation $P_{\rm s}$, PD $=f_{\rm s}P_{\rm s}$, and our limit gives
\begin{equation}
f_{\rm s}\,P_{\rm s}<3.9~{\rm per~cent}\quad(99~{\rm per~cent}).
\end{equation}
Scattered light polarised at least as much as in Cygnus~X-3 ($P_{\rm s}>20$~per~cent) can then supply at most 20~per~cent of the 2--8~keV flux, and light polarised above 50~per~cent, as expected for scattering from a funnel seen at this inclination \citep{Ahlberg2026}, less than 8~per~cent (Fig.~\ref{fig:disc}a). The hard components of Section~\ref{sec:hard}, with 14--31~per~cent of the flux, are allowed only if their polarisation is below 12--28~per~cent, and the reflection models, with 25--28~per~cent, only below 16--20~per~cent. These limits assume an unpolarised jet and apply to scattered light with the spectrum of the hard component, while the limit on the total emission does not depend on a model. They do not exclude a scattered component with a small flux fraction, such as the reflection of \citet{Middleton2021}, which peaks above 20~keV.

\subsection{Polarisation expected from a scattering funnel}
\label{sec:funnel}

The bound above depends on the polarisation $P_{\rm s}$ of the scattered light, which we estimate for a simple geometry. An unpolarised point source at the apex of a funnel with half-angle $\alpha$ illuminates the wall, and the funnel axis, which follows the jets, makes an angle $\eta$ with the line of sight that changes with precession phase as in Section~\ref{sec:kinematics}; $\eta=81\degr$--$90\degr$ in our observation. Light scattered once by an electron through an angle $\chi$ is polarised, perpendicular to the scattering plane, by $\sin^2\chi/(1+\cos^2\chi)$, with $\cos\chi=\sin\alpha\sin\eta\cos\varphi+\cos\alpha\cos\eta$ for a scatterer at azimuth $\varphi$ on the wall. Adding the Stokes parameters around the wall gives
\begin{equation}
P_{\rm s}=\frac{\left|\oint\sin^2\chi\,\cos2\beta\,d\varphi\right|}{\oint(1+\cos^2\chi)\,d\varphi},
\end{equation}
where $\beta$ is the position angle on the sky of the direction from which the light arrives, measured from the projected axis; the light is polarised perpendicular to the projected axis. We take a wall that is optically thin to electron scattering, so that every azimuth contributes, and also the case where only the far wall is seen through the mouth of the funnel, as for an opaque wall. For a narrow funnel seen at $\eta=90\degr$ the scattering angle is $90\degr$ everywhere and $P_{\rm s}\rightarrow100$~per~cent, and for a wall covering the whole sphere $P_{\rm s}=0$.

\begin{figure}
\centering
\includegraphics[width=\textwidth]{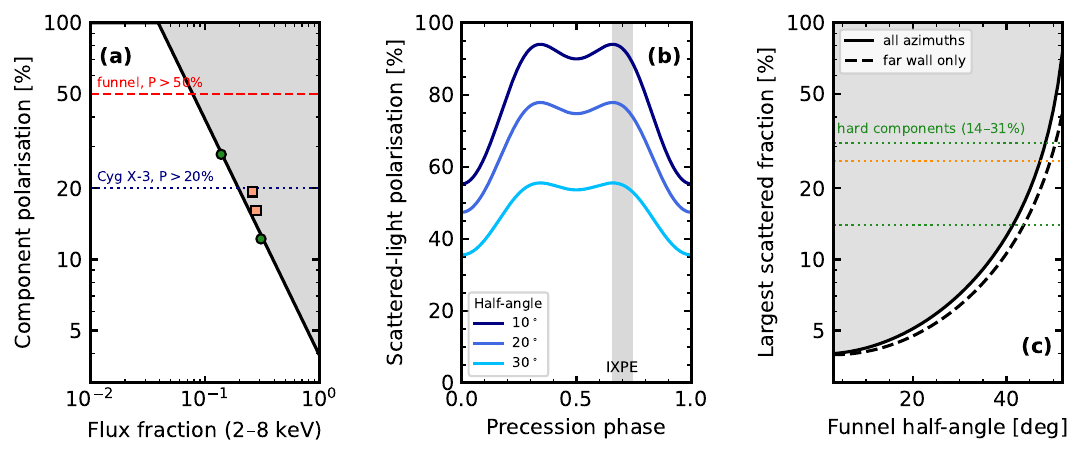}
\caption{Limits on scattered light. (a) Largest polarisation allowed (99~per~cent) for a component with a given flux fraction if the thermal jet is unpolarised (grey: excluded). Lines mark funnel scattering and Cygnus~X-3, and the symbols are the hard components (circles) and reflection models (squares) of our fits. (b) Polarisation of light scattered once from a funnel against precession phase for three half-angles; the band marks our observation. (c) Largest scattered flux fraction allowed by our limit against half-angle (solid: all azimuths; dashed: far wall only), compared with the hard components (dotted). A narrow funnel allows only 4--7~per~cent (Sections~\ref{sec:dilution} and \ref{sec:funnel}).}
\label{fig:disc}
\end{figure}

At the phases of our observation $P_{\rm s}$ is 97, 92, 77, 55, and 20~per~cent for $\alpha=5\degr$, $10\degr$, $20\degr$, $30\degr$, and $45\degr$ (Fig.~\ref{fig:disc}b), in agreement with the value above 50~per~cent of \citet{Ahlberg2026}. It varies with precession phase, from 55 to 94~per~cent for $10\degr$, and our observation covers the phases where it is highest. The scattered light can then supply at most 4.2, 5.1, and 7.1~per~cent of the flux for $10\degr$, $20\degr$, and $30\degr$ (4.1, 4.7, and 6.4~per~cent for the far wall; Fig.~\ref{fig:disc}c). This estimate assumes a single scattering and an unpolarised point source. Multiple scattering and absorption in an optically thick wall lower the polarisation, more so for a high albedo \citep{Ahlberg2026}, so $P_{\rm s}$ is an upper estimate and the limits on $f_{\rm s}$ weaken if the wall depolarises the light. A Monte Carlo calculation with multiple scattering is left for future work.

\subsection{Implications for the hard excess and super-critical accretion}
\label{sec:implications}

The hard components carry 14--31~per~cent of the 2--8~keV flux and the reflection models 25--28~per~cent, more than a funnel narrower than about $40\degr$--$48\degr$ can scatter without being detected. If the excess is light scattered from the funnel \citep{Middleton2021}, it must therefore be depolarised, for example by multiple scattering in an optically thick wall, or the funnel must be wide; otherwise it is not scattered light, and a hotter, unpolarised component of the jets becomes the natural alternative. In either case the polarised scattered light seen in Cygnus~X-3, which is also viewed through a thick envelope with a narrow outflow and is polarised at over 20~per~cent, nearly independent of energy and orthogonal to the direction of the radio ejections \citep{Veledina2024}, does not dominate the core of SS~433. The core is not a bright, polarised beam seen from the side; its X-rays are dominated by the thermal emission of the precessing jets, as the Doppler shifts of their lines show. Because the outflow orientation of SS~433 is known at every epoch from the precession ephemeris, these limits are a quantitative benchmark for funnel models of obscured ultraluminous X-ray sources \citep{Ahlberg2026}.

\subsection{The core in context}
\label{sec:compare}

The eastern lobe is strongly polarised with an angle that indicates a magnetic field along the jet, the signature of synchrotron emission from fast electrons in an ordered field \citep{Kaaret2024,Fan2026}, and the western lobe is consistent with no polarisation \citep{Kaaret2026}. The jets of SS~433 therefore emit thermal, unpolarised X-rays near the binary, and nonthermal, partly polarised X-rays only after they have been decelerated far from it; we use the published lobe results. Among other accreting sources, Cygnus~X-1 and LMC~X-3 have polarisation degrees of $4.0\pm0.2$~per~cent \citep{Krawczynski2022} and $3.2\pm0.6$~per~cent \citep{Svoboda2024} in 2--8~keV, the polarisation of 4U~1630$-$47 rises from about 6 to 10~per~cent between 2 and 8~keV \citep{Ratheesh2024}, and that of LMC~X-1 is below 1.1~per~cent \citep{Podgorny2023}. Our limit of 3.9~per~cent is below 4U~1630$-$47 and Cygnus~X-3 and comparable to Cygnus~X-1 and LMC~X-3, which we could not have detected with a minimum detectable polarisation of 7.2~per~cent. These sources are not known to be super-critical accretors behind a thick wind, so the comparison only sets the scale.

\subsection{Limitations and future tests}
\label{sec:caveats}

Our limits apply to the total emission averaged over 12~d at one precession phase. The model fits assume a constant polarisation in each component, which the direct measurement does not. We did not include instrumental systematic uncertainties or repeat the polarisation fit with the lines tied by the jet model, which would mainly affect the line limits, and we centred our regions on the measured peak instead of correcting the pointing solution. The funnel calculation predicts a polarisation that depends on precession phase, from 55 to 94~per~cent for a $10\degr$ funnel, so an observation near phase 0, when the jet is closest to the line of sight, a deeper exposure, and a calculation with multiple scattering would test the funnel picture further.

\section{Conclusions}
\label{sec:conc}

\begin{enumerate}
\item We report the first search for X-ray polarisation from the core of SS~433. The polarisation degree is $0.9\pm1.7$~per~cent in 2--8~keV, with a 99~per~cent upper limit of 3.9~per~cent, and the limits are 4.6~per~cent on the total emission, 5.0~per~cent on the continuum, and 39~per~cent on the lines in the joint fit. They hold in both halves of the observation and around the eclipse.
\item The non-detection fits a thermal origin. The emission lines are Fe\,{\sc xxv} and Ni\,{\sc xxvii} Doppler shifted by both jets, and their shifts give a precession phase within 0.04 cycles of the standard ephemeris, so the core spectrum is thermal emission from the precessing jets.
\item Since Stokes parameters add, a scattered component with flux fraction $f$ and polarisation $P$ has $fP<3.9$~per~cent. For a funnel of half-angle $10\degr$--$30\degr$, single scattering gives $P=55$--95~per~cent, so scattered light supplies at most 4--7~per~cent of the flux. These component limits assume an unpolarised jet, whereas the limit on the total emission does not depend on a model.
\item The hard excess carries 14--31~per~cent of the flux, so if it is scattered from the funnel it must be depolarised or the funnel must be wider than about $40\degr$; otherwise it is not scattered light. The core is not dominated by polarised scattered light as in Cygnus~X-3, and the limits are a quantitative benchmark for funnel models of a super-critical accretor.
\item In contrast with the polarised synchrotron emission of the eastern lobe, the core of SS~433 is unpolarised, so the jets are thermal near the binary and nonthermal only after deceleration far from it.
\item The only hint of polarisation is at $2$--$3\sigma$ in 4--6~keV in a $60\arcsec$ circle, which is not significant. Our single precession phase leaves the predicted variation with phase untested.
\item Regions must be centred on the measured peak and not on the catalogue position. A constant pointing error, also found in four LMC~X-3 observations, shifts the image by $17\arcsec$ here and gives an artificial polarisation of 19~per~cent in a small region at the catalogue position.
\end{enumerate}

\section*{Acknowledgements}

This work used data from the Imaging X-ray Polarimetry Explorer (IXPE), NuSTAR, and the Neil Gehrels Swift Observatory, obtained from the High Energy Astrophysics Science Archive Research Center (HEASARC). We used \textsc{ixpeobssim} \citep{Baldini2022}, \textsc{xspec} \citep{Arnaud1996}, and HEASoft.

\section*{Data Availability}

The IXPE, NuSTAR, and Swift data used in this work are public and available from HEASARC under the observation IDs in Table~\ref{tab:obs}. The reduced products and analysis scripts will be shared on reasonable request to the corresponding author.

\bibliographystyle{plainnat}
\bibliography{refs}

\begin{thebibliography}{37}
\providecommand{\natexlab}[1]{#1}
\providecommand{\url}[1]{\texttt{#1}}
\expandafter\ifx\csname urlstyle\endcsname\relax
  \providecommand{\doi}[1]{doi: #1}\else
  \providecommand{\doi}{doi: \begingroup \urlstyle{rm}\Url}\fi

\bibitem[{Abeysekara} et~al.(2018)]{Abeysekara2018}
A.~U. {Abeysekara} et~al.
\newblock {Very-high-energy particle acceleration powered by the jets of the
  microquasar SS 433}.
\newblock \emph{\nat}, 562:\penalty0 82, 2018.

\bibitem[{Ahlberg} et~al.(2026){Ahlberg}, {Veledina}, {Churazov}, and
  {Khabibullin}]{Ahlberg2026}
Varpu {Ahlberg}, Alexandra {Veledina}, Eugene {Churazov}, and Ildar
  {Khabibullin}.
\newblock {From reflection to scattering: Polarimetric signatures of
  funnel-type outflows. Modeling obscured ultraluminous X-ray sources}.
\newblock \emph{\aap}, 713:\penalty0 A216, 2026.
\newblock \doi{10.1051/0004-6361/202660328}.

\bibitem[{Arnaud}(1996)]{Arnaud1996}
K.~A. {Arnaud}.
\newblock {XSPEC: The First Ten Years}.
\newblock In \emph{Astronomical Data Analysis Software and Systems V}, volume
  101, page~17, 1996.

\bibitem[{Baldini} et~al.(2022){Baldini}, {Barbanera}, {Bonino},
  et~al.]{Baldini2022}
Luca {Baldini}, Matteo {Barbanera}, Raffaella {Bonino}, et~al.
\newblock {ixpeobssim: A simulation and analysis framework for the Imaging
  X-ray Polarimetry Explorer}.
\newblock \emph{SoftwareX}, 19:\penalty0 101194, 2022.

\bibitem[{Blundell} and {Bowler}(2004)]{Blundell2004}
Katherine~M. {Blundell} and Michael~G. {Bowler}.
\newblock {Symmetry in the Changing Jets of SS 433 and Its True Distance from
  Us}.
\newblock \emph{\apjl}, 616:\penalty0 L159, 2004.

\bibitem[{Brinkmann} et~al.(2005){Brinkmann}, {Kotani}, and
  {Kawai}]{Brinkmann2005}
W.~{Brinkmann}, T.~{Kotani}, and N.~{Kawai}.
\newblock {XMM-Newton observations of SS 433}.
\newblock \emph{\aap}, 431:\penalty0 575, 2005.

\bibitem[{Bucciantini} et~al.(2023){Bucciantini}, {Ferrazzoli}, {Bachetti},
  et~al.]{Bucciantini2023}
N.~{Bucciantini}, R.~{Ferrazzoli}, M.~{Bachetti}, et~al.
\newblock {Polarisation Leakage due to Errors in Track Reconstruction in Gas
  Pixel Detectors}.
\newblock \emph{\aap}, 672:\penalty0 A66, 2023.

\bibitem[{Burrows} et~al.(2005){Burrows}, {Hill}, {Nousek},
  et~al.]{Burrows2005}
D.~N. {Burrows}, J.~E. {Hill}, J.~A. {Nousek}, et~al.
\newblock {The Swift X-Ray Telescope}.
\newblock \emph{\ssr}, 120:\penalty0 165, 2005.

\bibitem[{Cherepashchuk} et~al.(2020){Cherepashchuk}, {Postnov}, {Molkov},
  {Antokhina}, and {Belinski}]{Cherepashchuk2019}
A.~M. {Cherepashchuk}, K.~A. {Postnov}, S.~V. {Molkov}, E.~A. {Antokhina}, and
  A.~A. {Belinski}.
\newblock {SS433: A massive X-ray binary in an advanced evolutionary stage}.
\newblock \emph{\nar}, 89:\penalty0 101542, 2020.

\bibitem[{Di Marco} et~al.(2022){Di Marco}, {Soffitta}, {Costa},
  et~al.]{DiMarco2022}
Alessandro {Di Marco}, Paolo {Soffitta}, Enrico {Costa}, et~al.
\newblock {A Weighted Analysis to Improve the X-Ray Polarization Sensitivity of
  the Imaging X-ray Polarimetry Explorer}.
\newblock \emph{\aj}, 163:\penalty0 170, 2022.

\bibitem[{Dinsmore} and {Romani}(2024)]{Dinsmore2024}
Jack~T. {Dinsmore} and Roger~W. {Romani}.
\newblock {Polarization Leakage and the IXPE Point-spread Function}.
\newblock \emph{\apj}, 962:\penalty0 183, 2024.

\bibitem[{Eikenberry} et~al.(2001){Eikenberry}, {Cameron}, {Fierce}, {Kull},
  {Dror}, {Houck}, and {Margon}]{Eikenberry2001}
S.~S. {Eikenberry}, P.~B. {Cameron}, B.~W. {Fierce}, D.~M. {Kull}, D.~H.
  {Dror}, J.~R. {Houck}, and B.~{Margon}.
\newblock {Twenty Years of Timing SS 433}.
\newblock \emph{\apj}, 561:\penalty0 1027, 2001.

\bibitem[{Fabrika}(2004)]{Fabrika2004}
Sergey {Fabrika}.
\newblock {The jets and supercritical accretion disk in SS433}.
\newblock \emph{Astrophys. Space Phys. Rev.}, 12:\penalty0 1, 2004.

\bibitem[{Fan} et~al.(2026){Fan}, {Dinsmore}, and {Romani}]{Fan2026}
Ningyue {Fan}, Jack~T. {Dinsmore}, and Roger~W. {Romani}.
\newblock {SS 433 Eastern Jet Turbulence Revealed by Spatially-Resolved IXPE
  Data Analysis}.
\newblock \emph{arXiv e-prints}, page arXiv:2611.03846, 2026.

\bibitem[{Gehrels} et~al.(2004){Gehrels}, {Chincarini}, {Giommi},
  et~al.]{Gehrels2004}
N.~{Gehrels}, G.~{Chincarini}, P.~{Giommi}, et~al.
\newblock {The Swift Gamma-Ray Burst Mission}.
\newblock \emph{\apj}, 611:\penalty0 1005, 2004.

\bibitem[{Harrison} et~al.(2013){Harrison}, {Craig}, {Christensen},
  et~al.]{Harrison2013}
Fiona~A. {Harrison}, William~W. {Craig}, Finn~E. {Christensen}, et~al.
\newblock {The Nuclear Spectroscopic Telescope Array (NuSTAR) High-energy X-Ray
  Mission}.
\newblock \emph{\apj}, 770:\penalty0 103, 2013.

\bibitem[{Kaaret} et~al.(2024){Kaaret}, {Ferrazzoli}, {Silvestri},
  et~al.]{Kaaret2024}
Philip {Kaaret}, Riccardo {Ferrazzoli}, Stefano {Silvestri}, et~al.
\newblock {X-Ray Polarization of the Eastern Lobe of SS 433}.
\newblock \emph{\apjl}, 961:\penalty0 L12, 2024.

\bibitem[{Kaaret} et~al.(2026){Kaaret}, {Dinsmore}, {Tsuji}, {Safi-Harb},
  {Fan}, {Romani}, et~al.]{Kaaret2026}
Philip {Kaaret}, Jack~T. {Dinsmore}, Naomi {Tsuji}, Samar {Safi-Harb}, Ningyue
  {Fan}, Roger~W. {Romani}, et~al.
\newblock {X-Ray Polarization of the Western Lobe of SS 433}.
\newblock \emph{\apj}, 1013:\penalty0 13, 2026.

\bibitem[{Khabibullin} et~al.(2016){Khabibullin}, {Medvedev}, and
  {Sazonov}]{Khabibullin2016jet}
Ildar {Khabibullin}, Pavel {Medvedev}, and Sergey {Sazonov}.
\newblock {Thermal X-ray emission from a baryonic jet: a self-consistent
  multicolour spectral model}.
\newblock \emph{\mnras}, 455:\penalty0 1414, 2016.

\bibitem[{Kislat} et~al.(2015){Kislat}, {Clark}, {Beilicke}, and
  {Krawczynski}]{Kislat2015}
F.~{Kislat}, B.~{Clark}, M.~{Beilicke}, and H.~{Krawczynski}.
\newblock {Analyzing the data from X-ray polarimeters with Stokes parameters}.
\newblock \emph{Astropart. Phys.}, 68:\penalty0 45, 2015.

\bibitem[{Komarov} et~al.(2016){Komarov}, {Khabibullin}, {Churazov}, and
  {Schekochihin}]{Komarov2016}
S.~{Komarov}, I.~{Khabibullin}, E.~{Churazov}, and A.~{Schekochihin}.
\newblock {Polarization of thermal bremsstrahlung emission due to electron
  pressure anisotropy}.
\newblock \emph{\mnras}, 461:\penalty0 2162, 2016.

\bibitem[{Kotani} et~al.(1996){Kotani}, {Kawai}, {Matsuoka}, and
  {Brinkmann}]{Kotani1996}
Taro {Kotani}, Nobuyuki {Kawai}, Masaru {Matsuoka}, and Wolfgang {Brinkmann}.
\newblock {Iron-Line Diagnostics of the Jets of SS 433}.
\newblock \emph{\pasj}, 48:\penalty0 619, 1996.

\bibitem[{Krawczynski} et~al.(2022){Krawczynski}, {Muleri}, {Dov{\v c}iak},
  et~al.]{Krawczynski2022}
Henric {Krawczynski}, Fabio {Muleri}, Michal {Dov{\v c}iak}, et~al.
\newblock {Polarized x-rays constrain the disk-jet geometry in the black hole
  x-ray binary Cygnus X-1}.
\newblock \emph{\sci}, 378:\penalty0 650, 2022.

\bibitem[{Magdziarz} and {Zdziarski}(1995)]{Magdziarz1995}
Piotr {Magdziarz} and Andrzej~A. {Zdziarski}.
\newblock {Angle-dependent Compton reflection of X-rays and gamma-rays}.
\newblock \emph{\mnras}, 273:\penalty0 837, 1995.

\bibitem[{Margon}(1984)]{Margon1984}
Bruce {Margon}.
\newblock {Observations of SS 433}.
\newblock \emph{\araa}, 22:\penalty0 507, 1984.

\bibitem[{Margon} and {Anderson}(1989)]{Margon1989}
Bruce {Margon} and Scott~F. {Anderson}.
\newblock {Ten Years of SS 433 Kinematics}.
\newblock \emph{\apj}, 347:\penalty0 448, 1989.

\bibitem[{Marshall} et~al.(2002){Marshall}, {Canizares}, and
  {Schulz}]{Marshall2002}
Herman~L. {Marshall}, Claude~R. {Canizares}, and Norbert~S. {Schulz}.
\newblock {The High-Resolution X-Ray Spectrum of SS 433 Using the Chandra
  HETGS}.
\newblock \emph{\apj}, 564:\penalty0 941, 2002.

\bibitem[{Middleton} et~al.(2021){Middleton}, {Walton}, {Alston},
  et~al.]{Middleton2021}
M.~J. {Middleton}, D.~J. {Walton}, W.~{Alston}, et~al.
\newblock {NuSTAR reveals the hidden nature of SS433}.
\newblock \emph{\mnras}, 506:\penalty0 1045, 2021.

\bibitem[{Podgorn{\'y}} et~al.(2023){Podgorn{\'y}}, {Marra}, {Muleri},
  et~al.]{Podgorny2023}
Jakub {Podgorn{\'y}}, Lorenzo {Marra}, Fabio {Muleri}, et~al.
\newblock {The first X-ray polarimetric observation of the black hole binary
  LMC X-1}.
\newblock \emph{\mnras}, 526:\penalty0 5964, 2023.

\bibitem[{Ratheesh} et~al.(2024){Ratheesh}, {Dovciak}, {Krawczynski},
  et~al.]{Ratheesh2024}
Ajay {Ratheesh}, Michal {Dovciak}, Henric {Krawczynski}, et~al.
\newblock {X-ray Polarization of the Black Hole X-ray Binary 4U 1630-47
  Challenges Standard Thin Accretion Disk Scenario}.
\newblock \emph{\apj}, 964:\penalty0 77, 2024.

\bibitem[{Svoboda} et~al.(2024)]{Svoboda2024}
Ji\v{r}\'{i} {Svoboda} et~al.
\newblock {First X-ray polarization measurement confirms the low black-hole
  spin in LMC X-3}.
\newblock \emph{\apj}, 960:\penalty0 3, 2024.

\bibitem[{Veledina} et~al.(2024){Veledina}, {Muleri}, {Dovciak},
  et~al.]{Veledina2024}
Alexandra {Veledina}, Fabio {Muleri}, Michal {Dovciak}, et~al.
\newblock {Cygnus X-3 revealed as a Galactic ultraluminous X-ray source by
  IXPE}.
\newblock \emph{Nat. Astron.}, 8:\penalty0 1031, 2024.

\bibitem[{Verner} et~al.(1996){Verner}, {Ferland}, {Korista}, and
  {Yakovlev}]{Verner1996}
D.~A. {Verner}, G.~J. {Ferland}, K.~T. {Korista}, and D.~G. {Yakovlev}.
\newblock {Atomic Data for Astrophysics. II. New Analytic Fits for
  Photoionization Cross Sections of Atoms and Ions}.
\newblock \emph{\apj}, 465:\penalty0 487, 1996.

\bibitem[{Vink} et~al.(2022){Vink}, {Prokhorov}, {Ferrazzoli}, {Slane}, {Zhou},
  et~al.]{Vink2022}
Jacco {Vink}, Dmitry {Prokhorov}, Riccardo {Ferrazzoli}, Patrick {Slane}, Ping
  {Zhou}, et~al.
\newblock {X-Ray Polarization Detection of Cassiopeia A with IXPE}.
\newblock \emph{\apj}, 938:\penalty0 40, 2022.
\newblock \doi{10.3847/1538-4357/ac8b7b}.

\bibitem[{Weisskopf} et~al.(2010){Weisskopf}, {Elsner}, and
  {O'Dell}]{Weisskopf2010}
Martin~C. {Weisskopf}, Ronald~F. {Elsner}, and Stephen~L. {O'Dell}.
\newblock {On understanding the figures of merit for detection and measurement
  of x-ray polarization}.
\newblock \emph{Proc. SPIE}, 7732:\penalty0 77320E, 2010.

\bibitem[{Weisskopf} et~al.(2022){Weisskopf}, {Soffitta}, {Baldini},
  et~al.]{Weisskopf2022}
Martin~C. {Weisskopf}, Paolo {Soffitta}, Luca {Baldini}, et~al.
\newblock {The Imaging X-ray Polarimetry Explorer (IXPE): Pre-Launch}.
\newblock \emph{J. Astron. Telesc. Instrum. Syst.}, 8:\penalty0 026002, 2022.

\bibitem[{Wilms} et~al.(2000){Wilms}, {Allen}, and {McCray}]{Wilms2000}
J.~{Wilms}, A.~{Allen}, and R.~{McCray}.
\newblock {On the Absorption of X-Rays in the Interstellar Medium}.
\newblock \emph{\apj}, 542:\penalty0 914, 2000.

\end{thebibliography}

\appendix

\section{Calculation of the upper limits}
\label{app:ul}

We extracted the Stokes parameters $I$, $Q$, and $U$ in a circle centred on the peak and subtracted the background from an annulus of $200\arcsec$--$300\arcsec$, scaled by area. The normalised parameters $q=Q/I$ and $u=U/I$ give $\mathrm{PD}=\sqrt{q^2+u^2}$ and $\psi=\frac{1}{2}\arctan(u/q)$, with a common uncertainty $\sigma$ \citep{Kislat2015}. Because PD is positive, it is biased high when the true polarisation is small. For a true polarisation $p_0$, the measured PD follows the Rice distribution,
\begin{equation}
f(p\,|\,p_0,\sigma)=\frac{p}{\sigma^{2}}\exp\!\left[-\frac{p^{2}+p_0^{2}}{2\sigma^{2}}\right]
I_0\!\left(\frac{p\,p_0}{\sigma^{2}}\right),
\end{equation}
where $I_0$ is the modified Bessel function. The upper limit at confidence $C$ is the value of $p_0$ for which the probability of measuring PD as small as the observed $p_{\rm obs}$ is $1-C/100$,
\begin{equation}
\int_0^{p_{\rm obs}} f(p\,|\,p_0,\sigma)\,\mathrm{d}p = 1-\frac{C}{100},
\end{equation}
which we solve numerically for $C=99$. The MDP at 99~per~cent confidence is $4.29\,\sigma$ \citep{Weisskopf2010}. In the spectral fits the limits come from the change in $\chi^2$ with the polarisation amplitude, with the angle free, using $\Delta\chi^2=4.61$ (90~per~cent) and 9.21 (99~per~cent).

\section{Line identification and phase fit}
\label{app:lines}

The two narrow lines are at $6.464$ and $7.572$~keV in epoch 1 and $6.848$ and $7.948$~keV in epoch 2 (statistical uncertainties of 4--12~eV). If both lines come from the same jet they share a Doppler factor, so their energy ratio equals the ratio of the rest energies; the measured ratios are $1.171$ and $1.161$. We fixed the ratio to that of candidate line pairs and refit, and give the increase in $\chi^2$ over the fit with independent energies ($\chi^2=1143$ for 977 degrees of freedom in epoch 1 and 1318 for 993 in epoch 2) for epochs 1 and 2. Fe\,{\sc xxv} He$\alpha$ (6.700~keV) with Ni\,{\sc xxvii} He$\alpha$ (7.805~keV; ratio 1.165) gives 15.8 and 4.7. Fe\,{\sc xxv} He$\alpha$ with Fe\,{\sc xxv} He$\beta$ (7.881~keV; 1.176) gives 9.6 and 56.8, Fe\,{\sc xxv} He$\alpha$ with Fe\,{\sc xxvi} Ly$\alpha$ (6.966~keV; 1.040) gives 802 and 550, Fe\,{\sc xxvi} Ly$\alpha$ with Fe\,{\sc xxvi} Ly$\beta$ (8.252~keV; 1.185) gives 65 and 123, and Fe\,{\sc xxv} He$\alpha$ with Ni\,{\sc xxviii} Ly$\alpha$ (8.101~keV; 1.209) gives 386 and 287. Fe\,{\sc xxv} He$\alpha$ with Ni\,{\sc xxvii} He$\alpha$ is therefore the only pair that fits in both epochs, with a residual of about 40~eV in epoch 1 that is comparable to the NuSTAR energy-scale uncertainty.

A blend of two jets gives $1+z=\gamma$ at any phase, so epoch 1 does not measure the phase precisely: the width of the Fe\,{\sc xxv} line ($\sigma=0.19$~keV) is close to the NuSTAR resolution, which limits the jets to a separation below about 0.1~keV and the phase to $0.66\pm0.03$, against 0.665 from the ephemeris. Epoch 2 constrains the phase well because the lines are separated. The statistical uncertainty of $0.003$ follows from $\Delta\chi^2=1$ and the systematic one of $0.006$ from an energy-scale error of 20~eV. The ephemeris of \citet{Eikenberry2001} gives the epoch at which the two lines cross (JD~2443563.23) for the same period, and the two ephemerides give the same phases to better than 0.01 cycles. A precession phase is meaningful only together with its ephemeris, since other published ephemerides use different periods and epochs.

The receding-jet lines were added to the epoch-2 NuSTAR and Swift fit with the broad Gaussian retained, with a common width and free normalisations; the normalisation of the receding Fe\,{\sc xxv} line is $4.8\times10^{-4}$ ($4.2$--$5.4\times10^{-4}$, 90~per~cent) photons~cm$^{-2}$~s$^{-1}$, against $6.2\times10^{-4}$ for the approaching jet. The independent NuSTAR-only fit (local power law and three Gaussians in 5--9~keV, Cash statistic) gives lines at $6.09$, $6.85$, and $7.94$~keV in epoch 2 ($C=177$ for 186 degrees of freedom); the lowest is the receding-jet Fe\,{\sc xxv} line, predicted at 6.13~keV from the energy of the approaching-jet line, or 6.15~keV for a phase shifted by $+0.03$. In epoch 1 the same fit gives $6.46$ and $7.55$~keV and a weak, poorly constrained feature at 5.6~keV, which N.R. finds is not significantly required and which we do not interpret.

\section{Spectral evolution}
\label{app:epochs}

We fit the NuSTAR and Swift data of two epochs with the same model and independent normalisations: epoch 1 (November 9--10) with NuSTAR 31102002002 and Swift 03400206001, and epoch 2 (November 18--21) with NuSTAR 31102002004 and Swift 00035190046 and 00035190047. The Swift band was extended to 0.6--10~keV, and a phenomenological cool thermal component describes the soft excess. In epoch 1, $kT=22.5$~keV, the lines are at 6.46 and 7.57~keV, and $N_{\rm H}=1.2\times10^{22}$~cm$^{-2}$ ($\chi^2=1143$ for 977 degrees of freedom). In epoch 2, $kT=14.5$~keV, the lines are at 6.85 and 7.95~keV, $N_{\rm H}=0.94\times10^{22}$~cm$^{-2}$, and the cool component is not required ($\chi^2=1318$ for 993 degrees of freedom). The spectrum softens towards the eclipse, as the IXPE hardness does (Fig.~\ref{fig:lc}), and the line energies change as the jets precess (Section~\ref{sec:kinematics}). Our polarisation limits hold in both halves of the IXPE observation (Section~\ref{sec:results}), so this evolution does not hide polarisation at the level of our limits.

\end{document}